\documentclass[reprint, superscriptaddress, amsmath, amssymb, aps, prb]{revtex4-2}
\usepackage{graphicx,dcolumn,bm,xcolor,etoolbox,blindtext,upgreek,float,nicefrac,mathrsfs,mhchem,soul}
\usepackage[normalem]{ulem}
\usepackage[utf8]{inputenc}
\usepackage[OT1]{fontenc}
\usepackage{booktabs}
\usepackage[T1]{fontenc}

\definecolor{prlblue}{RGB}{46, 48, 146}
\definecolor{natcommblue}{RGB}{0, 104, 165}
\usepackage[colorlinks=true,citecolor=prlblue,urlcolor=prlblue,linkcolor=prlblue]{hyperref}
\usepackage{silence}
\newcommand{\HP}[1]{\textcolor{black}{#1}}
\newcommand{\DP}[1]{\textcolor{black}{#1}}

\begin{document}
\title{Non-monotonic Anomalous Hall Scaling and Anisotropic Magneto-transport in Textured Films of Noncollinear Antiferromagnetic Mn$_3$SnN}

\author{Koushik Prabhakara}
\affiliation{Department of Physics, Morgan State University, Baltimore, Maryland 21251, USA}
\author{Hari Paudyal}
\affiliation{Department of Physics and Astronomy, University of Iowa, Iowa City, Iowa 52242, USA}
\author{Thomas Parker}
\affiliation{U.S. Army Research Lab, Aberdeen Proving Ground, 
Maryland 21005, USA}
\author{Shiva Pokhrel}
\author{Rajeswari Kolagani}
\affiliation{Department of Physics, Towson University, 
Towson, Maryland 21252, USA}
\author{Durga Paudyal}
\affiliation{Department of Physics and Astronomy, University of Iowa, Iowa City, Iowa 52242, USA}
\author{Ramesh C Budhani}
\email{ramesh.budhani@morgan.edu}
\affiliation{Department of Physics, Morgan State University, Baltimore, Maryland 21251, USA}

\date{\today}

\begin{abstract}
The emergence of the anomalous Hall effect in antiferromagnets has opened new avenues for probing the interplay between noncollinear spin order, magnetic symmetry, and electronic topology. Here, we investigate the anomalous Hall response and anisotropic magneto-transport in Mn$_3$SnN thin films through transport measurements and first principles calculations. The anomalous Hall conductivity (AHC) exhibits a pronounced nonmonotonic temperature dependence, despite the monotonic evolution of longitudinal conductivity. This behaviour is accompanied by a breakdown of conventional anomalous Hall effect scaling. A phenomenological sinusoidal model incorporating a linearly temperature-dependent effective spin rotation angle captures the evolution of experimental AHC. First-principles noncollinear calculations reveal a maximum Berry-curvature contribution for the $\Gamma^{4g}$ and symmetry-enforced cancellation for ideal $\Gamma^{5g}$ spin configurations of the antiperovskite Mn$_3$SnN. Calculations incorporating intermediate configurations provide the microscopic support for the measured changes in the AHC, directly linking the nonmonotonic Hall response to temperature-driven magnetic restructuring. Angle-dependent magneto-transport measurements provide complementary evidence for the evolution of the magnetic states. Together, these findings establish how noncollinear antiferromagnetism and magnetic symmetry govern Berry curvature in Mn$_3$SnN.
\end{abstract}

\maketitle

\section{Introduction}
\noindent
The anomalous Hall effect (AHE) is traditionally considered a signature of ferromagnetism \cite{nagaosa2010anomalous,pugh1930hall,karplus1954hall}. However, noncollinear antiferromagnets (NAFMs) challenge this notion due to a finite Berry curvature of charge carrier states in the momentum space, even when their sublattice moments nearly compensate \cite{smejkal2022anomalous,manna2018heusler,guo2025spin,wang2026discovery,wang2023emergent}. The relevant quantity here is not simply the net magnetization, but the symmetry of the spin texture and its coupling to the electronic bands. Consequently, changes in magnetic configuration can reshape the Berry-curvature distribution and alter the magnitude or sign of the anomalous Hall conductivity ($\sigma_{xy}^{AHE}$) \cite{gurung2019anomalous,okamoto2026berry,manna2018from,shahi2024spin}. A central question is how this symmetry-sensitive response evolves when temperature changes the magnetic order, scattering, and longitudinal conductivity, simultaneously. Two families of Mn-based noncollinear antiferromagnets provide important settings for investigating the origin of the AHE. The hexagonal compounds Mn$_3$X (X = Sn, Ge), where Mn moments form kagome-lattice spin arrangements, established the significance of the Berry-curvature-related Hall transport \cite{chen2021anomalous,nayak2016large,taylor2020anomalous,markou2018noncollinear}. A distinct but related family of NAFMs is the antiperovskite manganese nitrides Mn$_3$AN, where A represents Sn, Ni, or Ga. Here, Mn atoms occupy face-centred sites and form triangular magnetic networks within the (111) planes \cite{torres2022anomalous,keshri2025unlocking,hajiri2021spin}. The competing exchange interactions, magnetic anisotropy, and lattice degrees of freedom in these antiperovskites produce complex magnetic and structural behaviour that can be tuned by temperature, strain, and composition. This sensitivity makes these materials an attractive platform for examining how magnetic symmetry is reflected in transport.

\noindent Here, Mn$_3$SnN is particularly interesting because its noncollinear magnetic configurations are associated with distinct Hall responses \cite{gurung2019anomalous}. Neutron-diffraction studies of the bulk Mn$_3$SnN have established a complex temperature-dependent phase diagram and spin rotation within the triangular Mn planes \cite{fruchart1977magnetic}. The noncollinear magnetic order of this compound permits distinct spin configurations, conventionally labelled as $\Gamma^{4g}$ and $\Gamma^{5g}$ configurations, that have different implications for the intrinsic $\sigma_{xy}^{AHE}$ \cite{rimmler2023atomic}. A finite $\sigma_{xy}^{AHE}$ is allowed for the ideal $\Gamma^{4g}$ configuration, whereas relevant Berry-curvature contributions cancel for the ideal $\Gamma^{5g}$ configuration \cite{rimmler2023atomic,you2020room}. Experiments on epitaxial Mn$_3$SnN films have demonstrated a room-temperature AHE whose magnitude depends on growth-induced strain \cite{you2020room}. Subsequent structural refinement and calculations showed that Mn displacements can lower the structural symmetry, induce weak spin canting, and enable a measurable AHE. The continuous temperature evolution of the $\sigma_{xy}^{AHE}$ was interpreted in terms of spin rotation within the kagome plane \cite{rimmler2023atomic}. These findings establish a connection between magnetic symmetry and Hall transport but leave scope to examine how this response evolves alongside conductivity and other transport anisotropies.

\noindent An outstanding question is how the anomalous Hall response evolves alongside longitudinal transport and other manifestations of magnetic anisotropy. The most celebrated scaling relation of AHE, $\rho_{xy}^{\mathrm{AHE}} = \alpha\rho_{xx} + \beta\rho_{xx}^{2}$ provides a phenomenological description in which the linear term is commonly associated with skew scattering, while the quadratic term can include side-jump and intrinsic contributions \cite{wang2018large,hou2015multivariable,tian2009proper,li2025microscopic}. However, a single set of coefficients need not adequately describe a temperature range over which scattering, electronic structure, or magnetic configuration change. Earlier, a nonmonotonic temperature dependence of
$\sigma_{xy}^{\mathrm{AHE}}$ has been reported in MnPtGa, alongside a thermally induced spin-reorientation transition \cite{ibarra2022anomalous}, and also in the bicollinear antiferromagnet FeTe \cite{wang2026nonmonotonic}. In c-axis textured films of Mn$_3$Sn, the non-monotonic temperature dependence of the anomalous Hall resistivity ($\rho_{xy}^{AHE}$) has been discussed in the context of changes in the magnetic structure \cite{sharma2023planar}. On the other hand, deviations from the Tian--Ye--Jin scaling law in L2$_1$-ordered Co$_2$MnGa films have been attributed tentatively to additional extrinsic contributions arising from phonon-induced skew scattering \cite{toyama2026potential}. These observations suggest that deviations from conventional AHE scaling may have different physical origins. Further, the anisotropic magnetoresistance (AMR) and planar Hall effect (PHE) provide complementary measurements of angle-dependent longitudinal and transverse resistivity. Their temperature dependence can reveal transport anisotropies that accompany changes in the magnetic state of the material. For example, AMR and PHE have been shown to vary across magnetic phases in Mn$_3$Sn \cite{sharma2023planar}.

{\parskip=0pt\noindent}This work investigates the anomalous Hall response and angular magneto-transport of reactively sputter-deposited Mn$_3$SnN films. The results establish a non-monotonic temperature dependence of the $\rho_{xy}^{AHE}$, which cannot be described in the framework of the conventional scaling relation with a single set of coefficients. Depending on the temperature, separate regimes in the relation between $\rho_{xy}$ and $\rho_{xx}$ are seen with different $\alpha$ and $\beta$ including a change of their signs. In conjunction with AHE, we have examined AMR and PHE and compared their temperature dependence to gain further insight into the evolution of magnetic state, while first-principles Berry-curvature calculations for the $\Gamma^{4g}$ and $\Gamma^{5g}$ spin configurations test whether temperature-dependent magnetic symmetry governs the transport evolution. Combining multi-regime Hall scaling and angular magneto-transport with Berry-curvature analysis suggests that the non-monotonic temperature dependence of the AHE is closely associated with thermally driven spin reorientation rather than conventional scattering changes alone, demonstrating how subtle symmetry evolution in a non-collinear antiferromagnet regulates competing transverse transport channels in Mn$_3$SnN. Films grown under different nitrogen flow conditions exhibit qualitatively similar anomalous Hall behaviour, including a nonmonotonic temperature dependence and distinct scaling regimes.

\section{Methods}
\subsection{\DP{Experimental}}
\noindent Thin films with stack structure of [100] MgO/Mn$_3$SnN (100 nm)/Al (3 nm) were deposited by reactive DC magnetron sputtering of Mn$_{75}$Sn$_{25}$ (99.99\%) target in an Ar + N$_2$ gas mixture followed by sputtering of Al (99.99\%) in pure argon. The depositions were carried out in a load-lock multi-target high vacuum sputtering system with a base pressure of $\sim 8 \times 10^{-9}$ Torr. The optimized growth temperature was 400$^{\circ}$ C, while the nitrogen concentration was varied by adjusting the Ar:N$_2$ gas flow ratio to obtain N$_2$ fractions of 9 and 6\%, maintaining a constant working pressure of 5 mTorr. The films were deposited at a growth rate of approximately 0.075 nm/s. Finally, a 3-nm thick Al capping layer was deposited at room temperature to protect the films from oxidation. The crystal structure and phase purity of the films were determined from X-ray diffraction patterns obtained using Rigaku SmartLab X-ray diffractometer. The magnetization and electrical transport measurements down to 5 K were performed in a physical property measurement system equipped with a 9-tesla superconducting magnet.

\subsection{\DP{Computational}}

\noindent \HP{First-principles electronic structure calculations were performed within the framework of density functional theory (DFT) using the projector augmented-wave (PAW) method~\cite{Bloechl1994,Kresse1999} implemented in the Vienna \textit{ab initio} Simulation Package (VASP)~\cite{Kresse1993,Kresse1996}. Exchange-correlation effects were treated within the generalized gradient approximation (GGA) via the Perdew--Burke--Ernzerhof (PBE) functional~\cite{Perdew1996}. The crystal structure of cubic antiperovskite Mn$_3$SnN was first relaxed in a collinear ferromagnetic state without spin--orbit coupling (SOC), yielding an equilibrium lattice constant of $3.87324~\text{\AA}$. A plane-wave kinetic-energy cutoff of 500~eV was used together with a $12\times12\times12$ $\mathbf{k}$-point mesh to sample the Brillouin zone. The electronic self-consistency was converged to $10^{-6}$~eV, and ionic positions were relaxed until the total energy converged within $10^{-5}$~eV.}

\noindent \HP{Using the relaxed structure, noncollinear antiferromagnetic calculations including SOC were carried out for the $\Gamma^{4g}$ and $\Gamma^{5g}$ magnetic configurations. Each of the three Mn magnetic moments was initialized with a magnitude of $3~\mu_{\mathrm{B}}$ in a coplanar triangular arrangement within the $(111)$ plane, with $120^\circ$ relative angles between neighboring moments. The $\Gamma^{4g}$ and $\Gamma^{5g}$ configurations are related by a $90^\circ$ rotation of the triangular spin texture about the $[111]$ axis. To trace the evolution of the electronic structure and anomalous Hall response between these states, additional noncollinear configurations were generated by rotating the Mn moments within the $(111)$ plane. The magnetic moment on the $i^{\mathrm{th}}$ Mn site was initialized as $\mathbf{M}_i(\theta)=\mathbf{M}_i^{\Gamma^{5g}}\cos\theta+\mathbf{M}_i^{\Gamma^{4g}}\sin\theta$, where $\mathbf{M}_i^{\Gamma^{5g}}$ and $\mathbf{M}_i^{\Gamma^{4g}}$ represent the moment vectors in the limiting configurations at $\theta=0^\circ$ and $90^\circ$, respectively, and $\theta=180^\circ$ corresponds to the time-reversed counterpart of the initial $\Gamma^{5g}$ state. A total of 14 magnetic configurations were examined over the angular range $0^\circ\leq\theta\leq180^\circ$, and self-consistent calculations yielded the magnetic moments and total energies for each configuration. Representative magnetic configurations along the rotation path are illustrated in Sec.~IV and Fig.~S4 of the Supplemental Material~\cite{SM}}.

\noindent \HP{To evaluate the intrinsic $\sigma_{xy}^{AHE}$, the SOC-included DFT electronic structures were mapped onto Wannier-based tight-binding Hamiltonians using the Wannier90 package~\cite{Mostofi2008,Pizzi2020}. Initial projections onto Mn $s$ and $d$, Sn $s$ and $p$, and N $p$ orbitals produced 50 spinor Wannier functions per primitive unit cell, constructed from 80 spinor Bloch bands on a uniform $12\times12\times12$ $\mathbf{k}$-point grid. The outer disentanglement and frozen energy windows were chosen to accurately capture the electronic states near the Fermi level, and the resulting Wannier Hamiltonians were used to compute the Berry-curvature-driven $\sigma_{xy}^{AHE}$.}

\noindent \HP{The intrinsic $\sigma_{xy}^{AHE}$ was evaluated within the Berry curvature formalism~\cite{nagaosa2010anomalous, Xiao2010} according to
\begin{equation}
\sigma_{ij}(\mu)=-\frac{e^2}{\hbar}\sum_n\int_{\mathrm{BZ}}\frac{d^3\mathbf{k}}{(2\pi)^3}f_{n\mathbf{k}}(\mu)\Omega_{n,ij}(\mathbf{k})
\label{eq:ahc_berry}
\end{equation}
where $f_{n\mathbf{k}}(\mu)$ denotes the Fermi--Dirac occupation factor at chemical potential $\mu$, and $\Omega_{n,ij}(\mathbf{k})$ is the Berry curvature of the $n$th band, given by
\begin{equation}
\Omega_{n,ij}(\mathbf{k})=-2\hbar^2\operatorname{Im}\sum_{m\ne n}\frac{\langle n\mathbf{k}|\hat{v}_i|m\mathbf{k}\rangle\langle m\mathbf{k}|\hat{v}_j|n\mathbf{k}\rangle}{(\varepsilon_{n\mathbf{k}}-\varepsilon_{m\mathbf{k}})^2}
\label{eq:berry_curvature}
\end{equation}
Here, $\hat{v}_i$ is the velocity operator along Cartesian direction $i$, and $\varepsilon_{n\mathbf{k}}$ is the corresponding band eigenvalue. The three independent antisymmetric tensor components, $\sigma_{xy}$, $\sigma_{yz}$, and $\sigma_{zx}$, were obtained by integrating over the three-dimensional Brillouin zone. To examine how the anomalous Hall response depends on the near-Fermi-level electronic structure, the $\sigma_{xy}^{AHE}$ was computed across a range of chemical potentials $\mu$ for each magnetic configuration. In addition, $\mathbf{k}$-mesh convergence and broadening dependence were examined for the $\Gamma^{4g}$ ($\theta=90^\circ$) configuration, as detailed in Sec.~VI and Figs.~S6 and S7 of the Supplemental Material~\cite{SM}. The calculated $\sigma_{xy}^{AHE}$ exhibits weak variations beyond a $71\times71\times71$ $\mathbf{k}$-mesh, with the three tensor components satisfying the expected threefold rotational symmetry ($\sigma_{xy}\approx\sigma_{yz}\approx\sigma_{zx}$) about the $[111]$ axis. Accordingly, a dense $121\times121\times121$ $\mathbf{k}$-mesh was adopted for the subsequent calculations. Varying the numerical regularization parameter $\eta$ from $1$ to $100$~meV further motivated the choice of $\eta=10$~meV as a compromise between numerical stability and the preservation of energy-resolved spectral features in the $\sigma_{xy}^{AHE}$.}

\begin{figure}
    \centering
    \centering
    \includegraphics[width=0.99\linewidth]{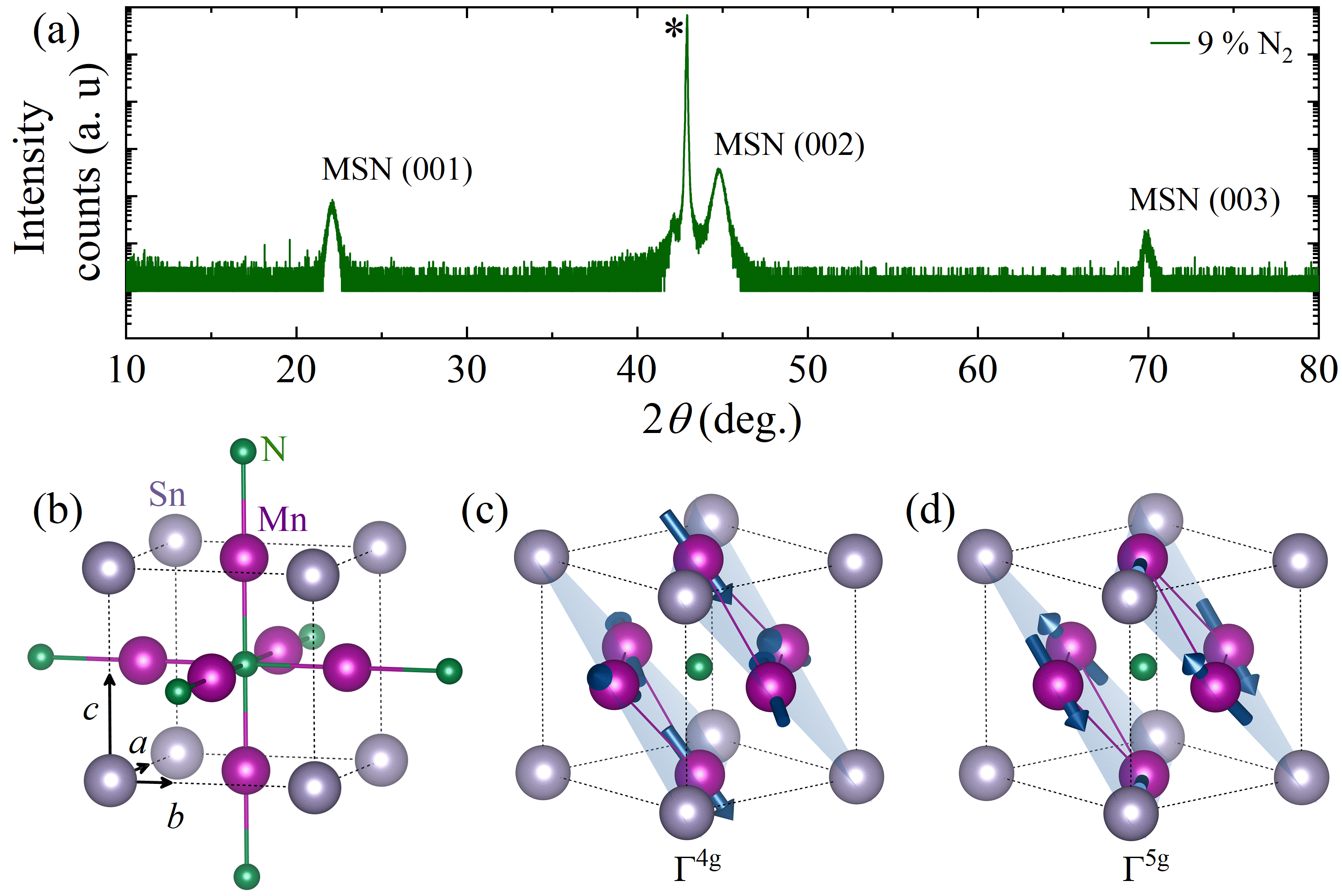}
    \caption{(a) Out-of-plane X-ray diffraction pattern of the Mn$_3$SnN thin film grown on MgO (100) substrate. The asterisk denotes the MgO (200) substrate reflection. (b) Schematic representation of the cubic antiperovskite crystal structure of Mn$_3$SnN. Purple, gray, and green spheres represent Mn, Sn, and N atoms, respectively. Schematic representations of the noncollinear antiferromagnetic (c) $\Gamma^{4g}$ and (d) $\Gamma^{5g}$ spin configurations. Arrows indicate the Mn magnetic moments, and the blue planes represent the Mn triangular (111) planes.}
    \label{fig1}
\end{figure}

\section{Results and Discussion}
\subsection{\DP{Structure}}
\noindent Figure~\ref{fig1}(a) shows the out-of-plane X-ray diffraction pattern of the Mn$_3$SnN thin film grown with 9\% N$_2$ on an MgO (100) substrate. The peaks at $\sim$ 22.10$^{\circ}$, 44.79$^{\circ}$, and 70.00$^{\circ}$ are indexed as (001), (002), and (003) planes of Mn$_3$SnN, respectively, while the sharp peak near 42.90$^{\circ}$, marked by an asterisk, corresponds to the (200) reflection of the MgO substrate. This observation of only (00$l$) Bragg peaks in the diffraction pattern shown in Fig.~1(a) indicates a (001) out-of-plane texture of the film. No additional distinct peaks corresponding to secondary crystalline phases are seen within the measured angular range. The out-of-plane lattice parameter, obtained by averaging the values derived from the three (00$l$) peaks, is approximately 4.031 \AA. This value compares well with the lattice parameter of 4.030 \AA\ reported for bulk Mn$_{3.1}$Sn$_{0.9}$N by Feng et al \cite{feng2007structural}. A comparison with the (001)-oriented Mn$_3$SnN films grown on MgO (100) by You et al. is noteworthy here \cite{you2020room}. They reported Mn$_3$SnN (002) reflection at $\sim$ 45.64$^{\circ}$ for a film deposited at 400 $^{\circ}$C with 9.1\% N$_2$ in argon, which yields an out-of-plane lattice parameter of 3.972 \AA. However, in our film, the (002) reflection occurs considerably closer to the bulk reference position of 44.60$^{\circ}$. While the growth temperature and the N$_2$ gas fraction are nearly identical in the two cases, the films studied by You \textit{et al} were deposited using a Mn$_{81}$Sn$_{19}$ target at a working pressure of 3 mTorr, as opposed to the Mn$_{75}$Sn$_{25}$ target and 5 mTorr working pressure used in the present work. Further, our film is nearly three times thicker than that reported in Ref.~\cite{you2020room}. These differences in growth conditions and film thickness may influence the strain state of the films, thereby accounting for the differences in their out-of-plane lattice parameters. For comparison, the X-ray diffraction pattern of the film grown with 6\% N$_2$, which exhibits similar (001) out-of-plane texture, is presented in Fig. S1 of the Supplementary Material \cite{SM}. The out-of-plane lattice parameter of this film is $\sim$ 4.026 \AA. Additionally, X-ray photoelectron spectroscopy (XPS) measurements were also carried out to examine the possible presence of secondary phases in the films. No unambiguous spectroscopic signatures of such phases were identified. However, an accurate determination of the nitrogen stoichiometry of nitride films by XPS is often complicated by the surface-sensitive nature of the technique and compositional modifications that may occur during ion sputter cleaning. Therefore, the absolute nitrogen stoichiometry of the present films could not be reliably established from the XPS measurements \cite{bertoti2002characterization,greczynski2017core,lewin2018spectral,romanyuk2023depth}.

\noindent \HP{The crystal structure of Mn$_3$SnN, schematically illustrated in Fig.~\ref{fig1}(b), belongs to the cubic antiperovskite family (space group $Pm\bar{3}m$), with Sn atoms occupying the cube corners, Mn atoms at the face centers, and N atoms at the body center. The Mn sublattice forms geometrically frustrated, kagome-like networks of corner-sharing triangles within the \{111\} planes, providing a structural basis for noncollinear antiferromagnetic ordering. The interplay between competing magnetic exchange interactions and magnetocrystalline anisotropy can stabilize distinct noncollinear magnetic configurations and drive temperature-dependent spin reorientation, as reported in bulk Mn$_3$SnN \cite{fruchart1978magnetic}. In particular, powder neutron-diffraction studies have revealed a rotation of the triangular arrangement of Mn magnetic moments within the (111) plane upon cooling, evolving from the $\Gamma^{4g}$ configuration toward the $\Gamma^{5g}$ configuration \cite{fruchart1977magnetic}. Fig.~\ref{fig1}(c) and (d) illustrate these two magnetic configurations, in which the Mn moments maintain a coplanar 120$^{\circ}$ arrangement with vanishing net magnetization but differ in their orientations relative to the underlying crystal lattice. The moments are oriented radially with respect to the Mn triangles in the $\Gamma^{4g}$ configuration and tangentially in the $\Gamma^{5g}$ configuration, with the two states related by a 90$^{\circ}$ rotation about the [111] axis. Despite their similar spin arrangements, the two configurations possess distinct magnetic symmetries and, consequently, fundamentally different intrinsic Hall responses. In the presence of spin-orbit coupling, the magnetic symmetry of the $\Gamma^{4g}$ configuration permits a finite intrinsic $\sigma_{xy}^{AHE}$, whereas the mirror symmetries preserved in the $\Gamma^{5g}$ configuration enforce cancellation of the Berry-curvature contributions upon integration over the Brillouin zone \cite{rimmler2023atomic,you2020room,you2022anomalous,zhou2020giant}. This symmetry-dependent Hall response provides a microscopic basis for understanding the sensitivity of the $\sigma_{xy}^{AHE}$ to spin reorientation in Mn$_3$SnN.}

\subsection{\DP{Magnetism and symmetry}}
\begin{figure}
    \centering
    \includegraphics[width=0.9\linewidth]{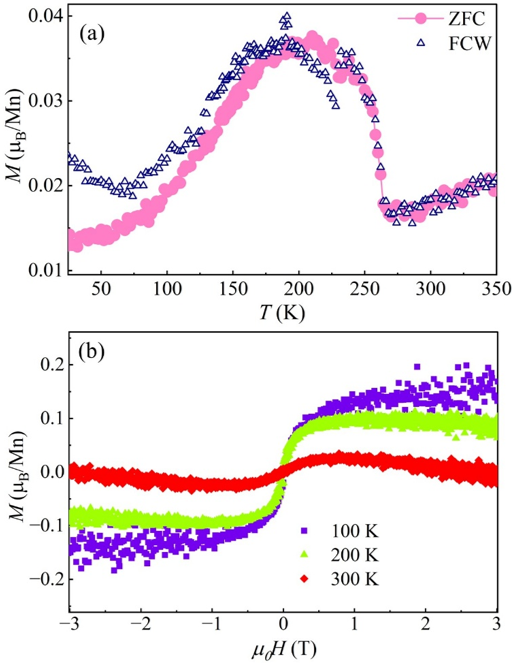}
    \caption{(a) Temperature dependence of magnetization measured in ZFC and FCW conditions under an applied field of 500~Oe. (b) Field dependence of magnetization in the range $\pm$3 Tesla at 100, 200 and 300~K.}
    \label{fig2}
\end{figure}

\noindent Figure~\ref{fig2}(a) shows the temperature dependence of the in-plane magnetization of the Mn$_3$SnN film measured under zero-field-cooled (ZFC) and field-cooled-warming (FCW) conditions in an applied field of 500 Oe. Upon lowering the temperature from 350 K, the magnetization remains relatively small and changes only gradually. However, below $\sim$ 260 K, it increases rapidly, reaching a broad maximum around $\sim$ 200 K. On further cooling, the magnetization decreases progressively as the temperature is lowered further. The FCW curve follows a broadly similar temperature dependence, although a discernible difference between the ZFC and FCW responses is observed at low temperatures. The onset of pronounced change in magnetization around $\sim$ 260 K is noteworthy in view of the complex temperature-dependent magnetic behaviour reported for Mn$_3$SnN. Feng et al. reported a broad cusp near 270 K in the ZFC magnetization and a corresponding anomaly in the ac susceptibility near $\sim$280 K, which they associated it with spin reorientation \cite{feng2007structural}. Neutron-diffraction measurements of bulk Mn$_3$SnN further established a temperature-dependent rotation of the triangular Mn spin arrangement within the (111) plane, together with additional magnetic and structural transitions at lower temperatures \cite{fruchart1977magnetic}. The anomaly observed here is therefore consistent with a temperature-dependent evolution of the noncollinear magnetic state.

\noindent Further, the field-dependent magnetization, $M(H)$, measured at 100, 200, and 300 K is shown in Fig.~\ref{fig2}(b). At 100 and 200 K, the curves exhibit a pronounced nonlinear response around zero field followed by a weaker field dependence at higher fields, whereas the response at 300 K is substantially smaller. Weak uncompensated moments have previously been observed in Mn$_3$SnN films and attributed to spin canting and complex exchange interactions associated with Mn displacements \cite{rimmler2023atomic}. Also, a weak parasitic ferromagnetic component associated with canting of moments was noted in bulk Mn$_{3.1}$Sn$_{0.9}$N system throughout the temperature range 5 -- 400 K \cite{feng2007structural}. Therefore, the nonlinear response observed here suggests the presence of weak uncompensated magnetic moments. Clearly, the temperature dependence of magnetization, together with the field-dependent response shown in Fig.~\ref{fig2}(b), indicates that the magnetic state of the film changes substantially across the measured temperature range. In particular, the broad anomaly at intermediate temperatures hints towards the temperature-dependent evolution of the noncollinear spin configuration. 

\noindent \HP The \textit{ab initio} calculated magnetic structures preserve a nearly ideal coplanar 120$^{\circ}$ triangular spin arrangement within the (111) kagome-like planes, a geometry stabilized by strong antiferromagnetic nearest-neighbour exchange interactions that frustrate collinear magnetic ordering. Each Mn atom hosts a robust local magnetic moment of approximately 2.0 $\mu_{\mathrm{B}}$, and the three noncollinear sublattice magnetizations remain nearly compensated throughout the lattice, yielding a vanishing or negligibly small net ferromagnetic moment. Crucially, the magnitude of these local Mn moments remains essentially invariant during the continuous collective spin rotation about the [111] axis that connects the high symmetry $\Gamma^{5g}$ and $\Gamma^{4g}$ magnetic configurations. This pronounced longitudinal stiffness indicates that the energetic and structural evolution across the rotational pathway is governed entirely by transverse angular reorientations of fixed-length spins, rather than longitudinal spin-amplitude fluctuations, Stoner-like itinerant band-splitting variations, or changes in on-site Hund's exchange-driven moment formation. Because the atomic magnetization strength is unaffected by the rotational angle $\theta$, the low-energy magnetic degrees of freedom are well captured within an effective local-moment description in which the subtle energy barriers between configurations arise primarily from relativistic spin-orbit coupling and higher-order magnetic anisotropy. Consequently, any dramatic variations in the electronic band structure, Berry curvature distribution, and intrinsic anomalous Hall response along this trajectory originate directly from the breaking of magnetic point-group symmetries and the tuning of spin-orbit-coupled band crossings, rather than modifications to the underlying magnetic moment magnitudes.

First-principles total-energy calculations reveal that the noncollinear $\Gamma^{4g}$ and $\Gamma^{5g}$ magnetic configurations are nearly degenerate, with the $\Gamma^{5g}$ state lying lower in energy by approximately 0.12 meV/f.u. Across the full set of investigated intermediate spin arrangements connecting these two irreducible representations, the total energy varies by merely $\sim$0.18 meV/f.u. This exceptionally flat energy profile reflects a shallow magnetic anisotropy energy (MAE) landscape associated with collective in-plane spin rotation within the (111) kagome-like planes. In this frustrated triangular network, dominant isotropic antiferromagnetic exchange interactions lock the Mn local moments into a rigid 120$^{\circ}$ coplanar motif, leaving the global azimuthal orientation within the (111) plane governed solely by higher-order relativistic spin--orbit coupling (SOC) and weak Dzyaloshinskii--Moriya interactions. Consistent with the weak energetic variation, the Wannier-interpolated electronic band structures for four representative magnetic configurations along the $\Gamma^{5g}$-to-$\Gamma^{4g}$ rotation path, presented in Sec. V and Fig S5. of the supplementary material, exhibit largely unchanged overall band dispersions, with multiple bands crossing the Fermi level, indicating that the metallic character is preserved across the investigated magnetic configurations. Localized momentum-resolved modifications nonetheless emerge, particularly near the $\Gamma$ point, where symmetry-allowed band splitting and shifts reflect the evolving magnetic point-group symmetry and SOC effects that govern the angle-dependent Berry curvature and intrinsic anomalous Hall response. Consequently, the weak azimuthal pinning renders the magnetic ground state highly susceptible to subtle internal or external perturbations, including epitaxial substrate strain, slight off-stoichiometry, chemical disorder, and minor lattice distortions. Such pronounced energetic competition among nearly degenerate noncollinear states provides a natural microscopic explanation for the experimentally observed temperature- and composition-driven spin-reorientation transitions and broad phase tunability across Mn-based antiperovskite nitrides, notably Mn$_{3.1}$Sn$_{0.9}$N \cite{feng2007structural}. Nevertheless, because these energy differences reside on the sub-meV scale-comparable to the intrinsic numerical precision limits of noncollinear density functional theory calculations-an unambiguous identification of the exact lowest-energy intermediate spin angle in an ideal, unperturbed cubic crystal remains precluded without accounting for explicit symmetry-breaking mechanisms.

Building directly on these near-degenerate energetics and momentum-resolved electronic features, the calculated band structures across the studied spin orientations retain broadly similar dispersions and robust metallic character, consistent with the experimentally observed metallic transport in Mn$_3$SnN. Nevertheless, subtle symmetry-allowed shifts, avoided crossings, and spin--orbit-driven band hybridizations induced by in-plane spin rotation can substantially reshape the Berry curvature distribution near the Fermi level. Specifically, small changes in interband energy separations, the lifting or shifting of nodal and near-nodal crossings, and variations in interband velocity matrix elements generate pronounced hotspots in the reciprocal-space Berry curvature. Consequently, rotating the magnetic order parameter from $\Gamma^{5g}$ configuration through intermediate angles to the $\Gamma^{4g}$ configuration produces distinct intrinsic anomalous Hall responses even when the gross electronic band dispersions appear nearly unchanged. Because the idealized, fully compensated magnetic structures considered here enforce strict sublattice cancellation within a pristine cubic lattice, they isolate the purely symmetry-driven topological and Berry-phase contributions without directly capturing the weak uncompensated ferromagnetic moments, out-of-plane spin canting, or magnetic domain-wall and chemical-inhomogeneity effects inferred from experimental magnetization measurements.

\subsection{\DP{Resistivity}}
\noindent We next examine whether this magnetic state of the film is reflected in its magneto-transport properties. Figure~\ref{fig3}(a) shows the temperature dependence of the longitudinal resistivity, $\rho_{xx}$ of a 100 nm thick Mn$_3$SnN film. The resistivity increases smoothly from approximately 78 $\mu\Omega$ cm at 5 K to 129 $\mu\Omega$ cm at 310 K, suggesting metallic behaviour. The residual resistivity ratio, defined as $\rho_{xx}(300\,\mathrm{K})/\rho_{xx}(5\,\mathrm{K})$, is $\sim$1.62, indicating substantial residual scattering in the film. No discernible anomaly is observed in $\rho_{xx}(T)$ in the intermediate-temperature range where the magnetization exhibits a broad maximum. A similar absence of a distinct resistive anomaly near the magnetic reorientation reported around $\sim$280 K was noted in bulk Mn$_{3.1}$Sn$_{0.9}$N \cite{feng2007structural}. Interestingly, a low temperature upturn in $\rho_{xx}$ was noted below $\sim$ 27 K in the case of bulk sample, which was attributed to a metal-nonmetal transition caused by static disorder. A similar increase in resistivity at low temperatures is not seen in our film. To analyse the temperature dependence of $\rho_{xx}$, the experimental data were fitted using a Bloch--Gr\"uneisen expression supplemented by a quadratic-in-temperature term \cite{malick2024large,inoue1998bandwidth}:

\begin{equation}
\rho_{xx}\left(T\right)=\rho_{0}+\rho_{BG}(T)+aT^{2},
\label{eq:resistivity}
\end{equation}

\noindent where $\rho_{0}$ is the residual resistivity, $\rho_{BG}$ represents the electron-phonon scattering contribution, and the quadratic term accounts for an additional temperature-dependent scattering contribution. The Bloch-Gr\"uneisen term is expressed as

\begin{equation}
\rho_{BG}(T)=\alpha_{el-ph}\left(\frac{T}{\theta_{D}}\right)^{n}
\int_{0}^{\frac{\theta_{D}}{T}}
\frac{x^{n}}{(e^{x}-1)(1-e^{-x})}dx,
\label{eq:bloch_gruneisen}
\end{equation}

\noindent where $\theta_{D}$ represents the Debye temperature, $\alpha_{el-ph}$ is the electron-phonon coupling parameter, and the exponent $n = 5$, as in the case of standard electron -- phonon scattering in metals \cite{cvijovic2011bloch,bloch1930elektrischen}. Supplementing the conventional Bloch-Gr\"uneisen expression with the quadratic term significantly improves the fit to the experimental data, as shown by the solid black curve in Fig.~\ref{fig3}(a). The fitting parameters are summarized in Table I. An estimate of the individual contributions in Eq.~\eqref{eq:resistivity} reveals that the quadratic term dominates over the Bloch-Gr\"uneisen term below $\sim$20 K. Further, the magnitude of the quadratic coefficient ($a = 1.71 \times 10^{-4}$ $\mu\Omega$ cm K$^{-2}$) is comparable to those reported for the metallic antiferromagnet EuAg$_4$Sb$_2$, magnetic alloy Co$_7$Zn$_7$Mn$_6$ and the correlated metallic system Ca$_{1-x}$Sr$_x$VO$_3$ \cite{malick2024large,inoue1998bandwidth,chowdhury2024effect}. The quadratic term may reflect additional electronic or magnetic scattering processes. The temperature-dependent longitudinal resistivity of the film grown with 6\% N$_2$ also exhibits metallic behaviour with no discernible anomaly down to 5 K, and the corresponding data and Bloch--Gr\"uneisen fitting are presented in Fig.~S2(a) and Table S1 of the Supplementary Material \cite{SM}.

\begin{table}[htbp]
    \centering
    \caption{Parameters obtained by fitting the temperature dependence of longitudinal resistivity to Eq.~(\ref{eq:resistivity}).}
    \label{table1}
    \begin{tabular}{lc}
        \toprule
        Parameters & Fitted values \\
        \midrule
        $\rho_0$ ($\mu\Omega\text{ cm}$) & $77.940 \pm 0.028$ \\
        $\alpha_{\text{el-ph}}$ ($\Omega\text{ cm}$) & $(9.96 \pm 1.25) \times 10^{-5}$ \\
        $\theta_D$ ($\text{K}$) & $218.86 \pm 2.11$ \\
        $a$ ($\mu\Omega\text{ cm K}^{-2}$) & $(1.713 \pm 0.016) \times 10^{-4}$ \\
        \bottomrule
    \end{tabular}
\end{table}

\subsection{\DP{Hall Response}}
\begin{figure}
    \centering
    \includegraphics[width=0.9\linewidth]{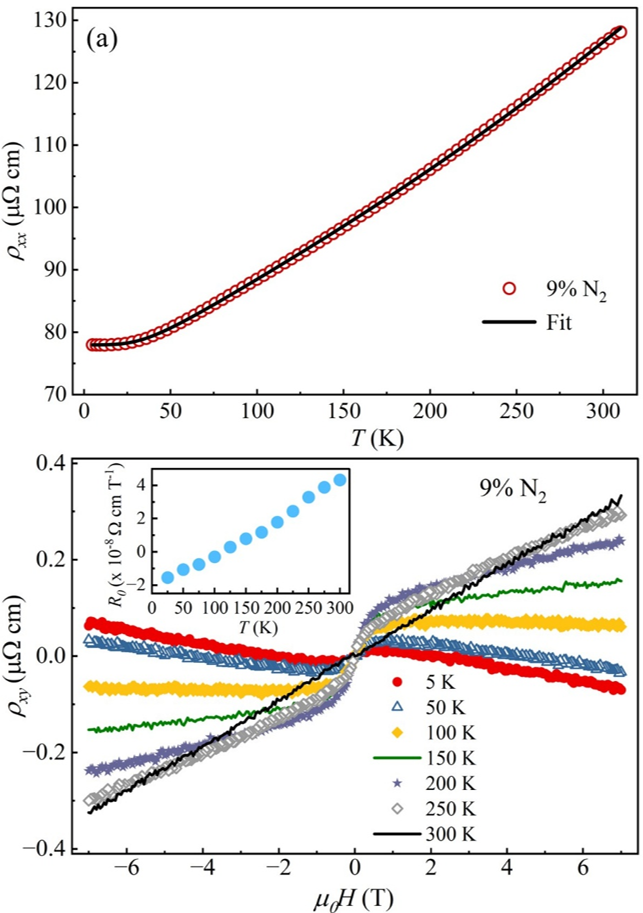}
   \caption{(a) Temperature dependence of longitudinal resistivity
in the range 5--310 K. The solid black line depicts the fit
to Eq.~(\ref{eq:resistivity}). (b) Field dependence of Hall
resistivity at various temperatures between 5 and 300 K.
The inset shows the plot of ordinary Hall coefficient as a
function of temperature.}
    \label{fig3}
\end{figure}

\begin{figure*}
    \centering
    \includegraphics[width=0.9\linewidth]{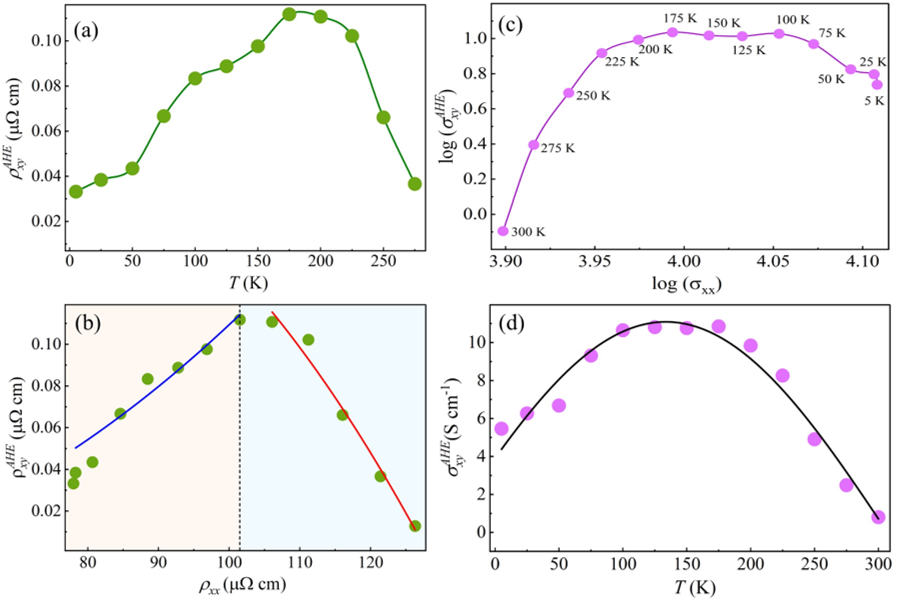}
    \caption{(a) Temperature dependence of anomalous Hall resistivity ($\rho_{xy}^{\rm AHE}$). (b) $\rho_{xy}^{\rm AHE}$ as a function of longitudinal resistivity ($\rho_{xx}$). Solid lines depict fits to Eq. (\ref{eq4:expt}). (c) Anomalous Hall conductivity ($\sigma_{xy}^{\rm AHE}$) as a function of longitudinal conductivity ($\sigma_{xx}$) plotted on a logarithmic scale. (d)  Temperature dependence of $\sigma_{xy}^{\rm AHE}$ where the solid line corresponds to a fit to Eq. (\ref{eq5:expt}).}
    \label{fig4}
\end{figure*}

\noindent Noncollinear antiferromagnets such as Mn$_3$SnN are of particular interest because their Hall response can be strongly influenced by the symmetry of the magnetic configuration. Fig.~\ref{fig3}(b) shows the field dependence of Hall resistivity, $\rho_{xy}$ measured at selected temperatures between 5 and 300 K. The $\rho_{xy}$ exhibits a pronounced dependence on temperature as well as on magnetic field. While at 300 K it is approximately linear over the entire range of field, distinct deviations from linearity develop on lowering the temperature at fields $\leq 1$ T. Beyond this field, the $\rho_{xy}$ is linear. The pronounced increase in $\rho_{xy}$ at low fields is indicative of anomalous Hall effect, although no hysteresis is seen in the $\rho_{xy}(H)$ data. However, the absence of hysteresis is consistent with the behaviour of $M(H)$, which is also non-hysteretic (Fig.~\ref{fig2}b). As discussed earlier, the appearance of the AHE in Mn$_3$SnN films is directly related to their magnetic symmetry. The ideal $\Gamma^{5g}$ magnetic configuration exhibits cancellation of the relevant Berry-curvature contributions, whereas the $\Gamma^{4g}$ configuration permits a finite intrinsic $\sigma_{xy}^{AHE}$ \cite{torres2022anomalous,keshri2025unlocking,hajiri2021spin,rimmler2023atomic,you2020room,you2022anomalous,zhou2020giant}. The observed temperature-dependent anomalous Hall response therefore provides a basis for examining the evolution of the magnetic state. The total Hall resistivity is generally expressed as;

\begin{equation}
\rho_{xy}=\rho_{xy}^{OHE}+\rho_{xy}^{AHE}
\label{eq:hall_resistivity}
\end{equation}

\noindent where the first term represents the ordinary Hall effect arising from the Lorentz force on mobile charges and the second term represents the anomalous Hall contribution \cite{pugh1930hall,dalui2025intrinsic,pugh1932hall}. Interestingly, the ordinary Hall coefficient ($R_0$), obtained from the slope of $\rho_{xy}$ in the field range 4-7 T, changes sign from positive to negative on cooling through $\sim$125 K, with no discernible anomaly in $\rho_{xx}$ ($T$) at this temperature, as seen from the inset of fig.~\ref{fig3}(b). At 300 K, $R_0 = 4.32 \times 10^{-8}$ $\Omega$ cm T$^{-1}$ yields an effective carrier concentration of $\sim$1.45 $\times 10^{22}$ cm$^{-3}$ within the single-carrier approximation. A similar sign reversal of $R_0$ has been reported in the antiperovskite compounds Mn$_3$GaN, Mn$_3$CuN, Mn$_3$NiN and Mn$_3$SnC \cite{nan2020controlling,boldrin2019the,matsumoto2017hall,huang2023magnetoresistance}. In a multiband metallic system, the sign of $R_0$ is governed not only by the relative populations of electron-like and hole-like carriers but also by their mobilities. The sign reversal observed here may, therefore, arise from changes in the relative contributions of different electronic bands to Hall transport as the temperature is lowered. Further, the $\rho_{xy}^{AHE}$ is obtained by separating the ordinary Hall contribution, which is linear in field, from the measured total $\rho_{xy}$. This was achieved at each temperature by extrapolation of the high field linear portion of the $\rho_{xy}$ and recording its zero-field intercept as the AHE contribution to the measured $\rho_{xy}$. Fig.~\ref{fig4}(a) shows the temperature dependence of the extracted $\rho_{xy}^{AHE}$, which increases progressively on cooling from 300 K and exhibits a maximum around $\sim$ 175 K, before decreasing at lower temperatures. This enhancement of $\rho_{xy}^{AHE}$ in the intermediate-temperature range occurs approximately in the same temperature regime as the broad maximum in the magnetization (Fig.~\ref{fig2}a), suggesting a possible relationship between the evolution of the magnetic state and the anomalous Hall response.

\noindent To examine the connection between the anomalous Hall and longitudinal resistivities, the $\rho_{xy}^{\mathrm{AHE}}$ is plotted as a function of $\rho_{xx}$, as shown in Fig.~\ref{fig4}(b). The data exhibit two distinct trends, separated approximately by the maximum in the $\rho_{xy}^{\mathrm{AHE}}$ at $\rho_{xx} = 101.51\ \mu\Omega\,\mathrm{cm}$. On cooling from 300 K, the $\rho_{xy}^{\mathrm{AHE}}$ increases with the decreasing $\rho_{xx}$ until it reaches its maximum value ($\sim$0.11 $\mu\Omega$ cm) at $\sim$175 K. However, both the $\rho_{xy}^{\mathrm{AHE}}$ and $\rho_{xx}$ decrease on further lowering the temperature. Thus, the nonmonotonic dependence of the Hall resistivity on $\rho_{xx}$ is a striking feature of Mn$_3$SnN antiferromagnetic kagome compound. As discussed earlier, the relationship between the anomalous Hall and longitudinal resistivities is commonly examined using the scaling relation;

\begin{figure}[h!]
    \centering
    \includegraphics[width=0.99\linewidth]{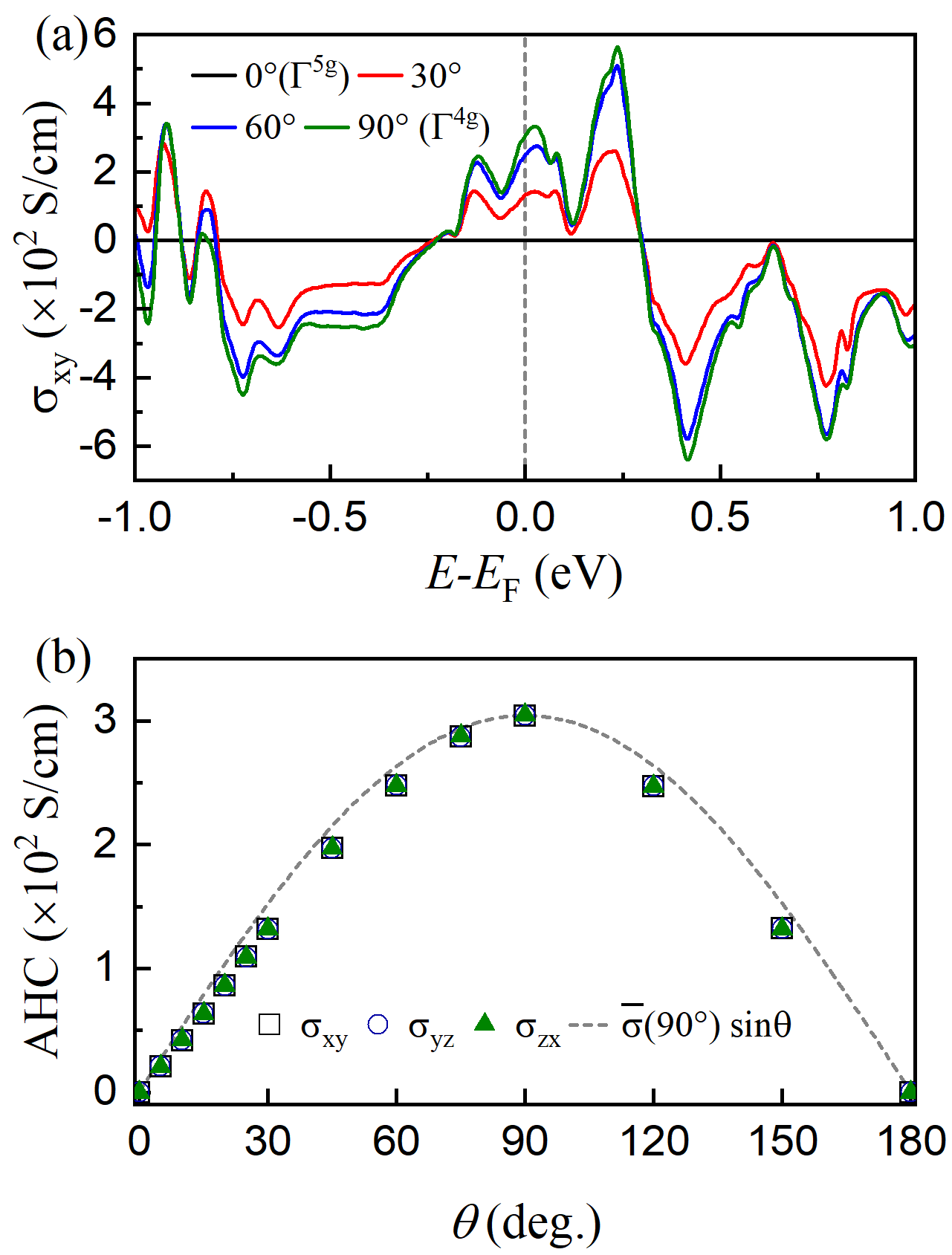}
    \caption{\HP{Evolution of the intrinsic AHC with the rotation of the noncollinear magnetic structure in Mn$_3$SnN. (a) Energy-dependent AHC $\sigma_{xy}$ for selected magnetic rotation angles $\theta=0^\circ$, $30^\circ$, $60^\circ$, and $90^\circ$, where $\theta=0^\circ$ and $90^\circ$ correspond to the $\Gamma^{5g}$ and $\Gamma^{4g}$ configurations, respectively. The vertical dashed line indicates the Fermi level. (b) Angular dependence of the three cyclic components of the AHC tensor, $\sigma_{xy}$, $\sigma_{yz}$, and $\sigma_{zx}$, evaluated at the Fermi level. The gray dashed curve represents the sinusoidal reference $\bar{\sigma}(90^\circ)\sin\theta$, where $\bar{\sigma}=(\sigma_{xy}+\sigma_{yz}+\sigma_{zx})/3$. The calculations reveal the suppression of the AHC in the $\Gamma^{5g}$ configuration, the emergence of a finite AHC upon magnetic rotation, and systematic deviations from a purely sinusoidal angular dependence.}} 
    \label{fig0-dft}
\end{figure}

\begin{equation}
    \rho_{xy}^{AHE} = \alpha\rho_{xx} + \beta\rho_{xx}^2
        \label{eq4:expt}
\end{equation}

where the linear and quadratic terms are associated with skew scattering and the combined intrinsic and side-jump contributions, respectively ~\cite{wang2018large,hou2015multivariable,tian2009proper}. In the present case, however, the striking opposing trend of $\rho_{xy}^{\mathrm{AHE}}$ and $\rho_{xx}$ separated by a critical temperature ($\sim 175\ \mathrm{K}$) does not adequately describe the experimental data with a single set of coefficients $\alpha$ and $\beta$. Accordingly, separate fits are performed on the two branches as shown in Fig.~\ref{fig4}(b). The corresponding fitting parameters, summarized in Table~\ref{table2}, are distinctly different, including a sign reversal of both $\alpha$ and $\beta$ in the low and high temperature regimes.

\begin{table}[htbp]
    \centering
    \caption{Parameters obtained by fitting Eq.~(6) to experimental data.}
    \label{table2}
    \begin{tabular}{lcc}
        \toprule
       Temperature regime & $\alpha$ & $\beta$ $(\Omega\text{ cm})^{-1}$ \\
        \midrule
        Low ($< 175\text{ K}$) & $-9.84 \times 10^{-4} \pm 2.84 \times 10^{-4}$ & $20.78 \pm 3.09$ \\
        High ($> 175\text{ K}$) & $6.34 \times 10^{-3} \pm 4.22 \times 10^{-4}$ & $-49.48 \pm 3.60$ \\
        \bottomrule
    \end{tabular}
\end{table}

\noindent Since the noncollinear spin arrangement in a kagome antiferromagnet like $\mathrm{Mn}_3\mathrm{SnN}$ may generate Berry curvature effects in Hall conductivity~\cite{gurung2019anomalous}, we have examined the dependence of Hall conductivity $\sigma_{xy}^{\mathrm{AHE}}$ on $\sigma_{xx}$ in Fig.~\ref{fig4}(c). The resulting trajectory is distinctly nonmonotonic; $\sigma_{xy}^{\mathrm{AHE}}$ increases rapidly on cooling from 300 K, reaches a broad maximum, followed by a drop on reaching 5 K, despite the continued increase in $\sigma_{xx}$ indicating a nonmonotonic trajectory in the conductivity plane. Figure~\ref{fig4}(d) shows the temperature dependence of $\sigma_{xy}^{\mathrm{AHE}}$ and similar to $\rho_{xy}^{\mathrm{AHE}}$, it exhibits a maximum at $\sim$175 K. The temperature dependence of $\sigma_{xy}^{\mathrm{AHE}}$ can be further examined in terms of the in-plane spin-rotation angle of the Mn moments within the $(111)$ kagome plane about the $[111]$ axis, keeping their mutual angular separation of $120^\circ$. The spin-rotation angle $\theta$, measured with respect to the crystallographic $[1\bar{1}0]$ direction for the corresponding Mn sublattice, characterizes the orientation of the triangular spin configuration relative to the crystal lattice~\cite{rimmler2023atomic}. In $\mathrm{Mn}_3\mathrm{SnN}$, a coherent rotation of the Mn moments by $90^\circ$ transforms the ideal $\Gamma^{5g}$ ($\theta = 0^\circ, 180^\circ$) configuration into the $\Gamma^{4g}$ ($\theta = 90^\circ, 270^\circ$) configuration, lifting the mirror-symmetry constraints responsible for the cancellation of the Berry curvature integral in the former configuration~\cite{gurung2019anomalous, rimmler2023atomic, you2020room}. The intermediate spin configurations possess a lower magnetic symmetry and can be described by a combination of the $\Gamma^{4g}$ and $\Gamma^{5g}$ irreducible representations. Between these configurations, the $\sigma_{xy}^{\mathrm{AHE}}$ has been shown to depend approximately sinusoidally on the in-plane spin angle, with a maximum magnitude for $\Gamma^{4g}$ and vanishing contributions for the ideal $\Gamma^{5g}$ configurations~\cite{rimmler2023atomic, zhou2019spin}. Motivated by this angular dependence, we describe the experimental $\sigma_{xy}^{\mathrm{AHE}}$ using a phenomenological expression;

\begin{figure*}
    \centering
    \includegraphics[width=0.9\linewidth]{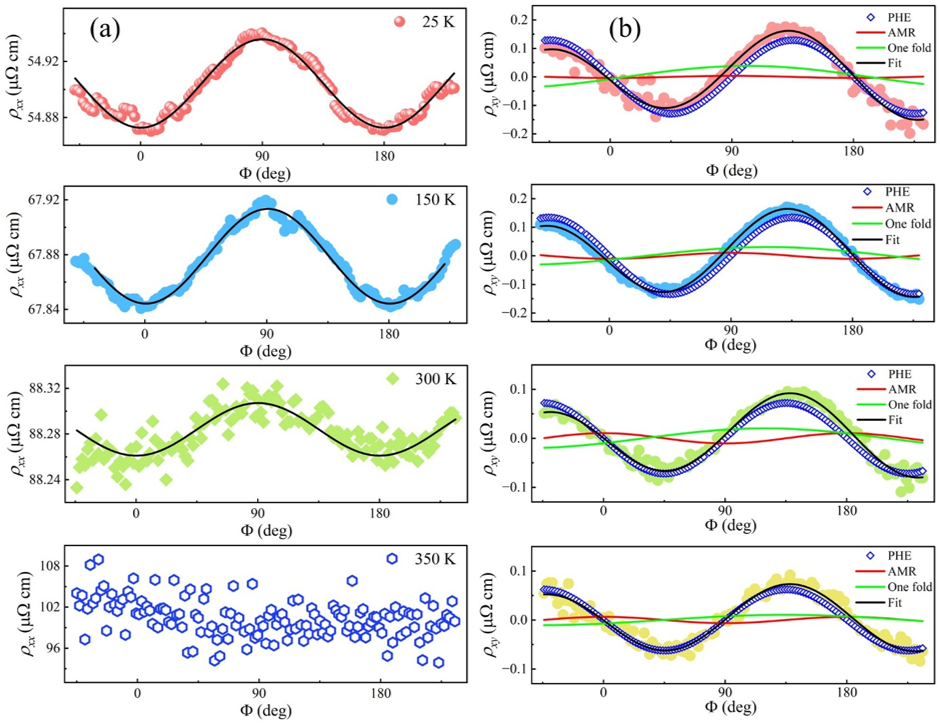}
    \caption{(a) The angular dependence of longitudinal resistivity (AMR) at various temperatures. Solid line depicts the fit corresponding to Eq.~(\ref{eq6:expt}). (b) The angular dependence of transverse resistivity at various temperatures. Solid line corresponds to fit using Eq.~(\ref{eq8:expt}).}
    \label{fig5}
\end{figure*}

\begin{equation}
    \sigma_{xy}^{\mathrm{AHE}} = \sigma_{\max} \sin\left[\frac{\pi}{180}(\theta_0 + bT)\right]
    \label{eq5:expt}
\end{equation}

where $\sigma_{\max}$ is the maximum $\sigma_{xy}^{\mathrm{AHE}}$, $\theta_0$ is the effective spin angle extrapolated to zero temperature and $b$ represents the temperature coefficient of the effective rotation angle. A fit of the experimental data to Eq.~\ref{eq5:expt} is shown in Fig~\ref{fig4}(d) as the solid black curve. This fit yields $\sigma_{\max} = 11.08\ \mathrm{S\,cm^{-1}}$, $\theta_0 = 20.66^\circ$ and $b = 0.52^\circ/\mathrm{K}$. The fitted $\sigma_{xy}^{\mathrm{AHE}}$ reaches maximum when the effective angle approaches $90^\circ$, corresponding to $\sim$134 K, calculated by using $T_{\max} = (90-\theta_0)/b$, in agreement with the broad maximum observed experimentally. Within this parametrization, the effective angular coordinate decreases continuously on cooling, from approximately 176$^\circ$ at 300 K to 23$^\circ$ at 5 K, passing through the ideal $\Gamma^{4g}$ orientation near $\sim$134 K. The spin configurations on either side of this temperature can thus be described in terms of a combination of the $\Gamma^{4g}$ and $\Gamma^{5g}$ components, with the relative contribution of the latter increasing as the spin configuration departs from the $\Gamma^{4g}$ configuration. It is noteworthy that the ideal $\Gamma^{5g}$ configuration is not reached within the investigated temperature range. The persistence of the $\Gamma^{4g}$ component is therefore consistent with the finite $\sigma_{xy}^{\mathrm{AHE}}$ observed down to 5 K. Further, the suppression of AHE at 300 K can be understood within this model in terms of closer proximity to the ideal $\Gamma^{5g}$ configuration. A partial rotation of the Mn moments towards $\Gamma^{5g}$, accompanied by a reduction in $\sigma_{xy}^{\mathrm{AHE}}$ without its complete disappearance, has also been recently reported in epitaxial $\mathrm{Mn}_3\mathrm{NiN}$ films~\cite{yao2026direct}. A related interpretation was proposed by Rimmler et al. for $(001)$-oriented $\mathrm{Mn}_3\mathrm{SnN}$ thin films on $\mathrm{SrTiO}_3$ substrates, where the effective spin angle was inferred from the normalized remanent $\sigma_{xy}^{\mathrm{AHE}}$ using an inverse-sine relation~\cite{rimmler2023atomic}. Here the spin angle varies continuously and approximately linearly with temperature. The temperature-dependent rotation of the Mn moments in bulk $\mathrm{Mn}_3\mathrm{SnN}$ has been established through neutron-diffraction measurements and discussed in the context of temperature-dependent magnetocrystalline anisotropy~\cite{fruchart1977magnetic}. In the present work, direct fitting of the measured $\sigma_{xy}^{\mathrm{AHE}}$ using the sinusoidal spin-rotation model described by Eq.~(\ref{eq5:expt}) yields an effective temperature coefficient of $\sim$0.52$^\circ$ K$^{-1}$. This coefficient provides a quantitative measure of the angular variation within the assumed model rather than a direct experimental determination of the spin rotation. Interestingly, the film grown with 6\% $\mathrm{N}_2$ also exhibits a nonmonotonic temperature dependence of $\sigma_{xy}^{\mathrm{AHE}}$ despite its lower longitudinal resistivity. Analysis of the corresponding data using Eq.~(\ref{eq5:expt}) yields a comparable effective temperature coefficient of $\sim$0.53$^\circ$ K$^{-1}$ and a characteristic temperature of $\sim$146 K (see Supplementary Material~\cite{SM}). The persistence of qualitatively similar Hall behaviour in the two films suggests a common physical origin of the nonmonotonic $\sigma_{xy}^{\mathrm{AHE}}$. To examine this connection microscopically, we investigate the Berry-curvature distributions and intrinsic $\sigma_{xy}^{\mathrm{AHE}}$ associated with the $\Gamma^{4g}$, $\Gamma^{5g}$ and intermediate configurations through first-principles calculations.

\noindent \HP Rather than scaling with net magnetization, the intrinsic anomalous Hall response in noncollinear antiperovskite nitrides is governed by magnetic point-group symmetry and momentum-space Berry curvature topology. In the cubic lattice, the mirror symmetries of the ideal $\Gamma^{5g}$ magnetic space group enforce exact pairwise cancellation of the Berry curvature $\Omega_n(\mathbf{k})$ upon integration over the Brillouin zone, yielding zero net $\sigma_{xy}^{\mathrm{AHE}}$. Breaking these mirror operations through collective in-plane spin rotation into the $\Gamma^{4g}$ configuration lifts this symmetry protection, unlocking a large intrinsic $\sigma_{xy}^{\mathrm{AHE}}$ driven by spin-orbit-coupled band crossings near the Fermi level. Across intermediate noncollinear spin textures, preserving threefold rotational symmetry about the $[111]$ axis constrains the independent antisymmetric conductivity tensor components to satisfy $\sigma_{xy} = \sigma_{yz} = \sigma_{zx}$. Consequently, the Hall pseudovector remains locked along the $[111]$ direction, enabling continuous, symmetry-tunable anomalous Hall transport even when the local Mn moments remain fully or nearly compensated.

\noindent \HP{\textit{Ab initio} calculations reveal a pronounced, nonmonotonic evolution of the intrinsic $\sigma_{xy}^{\mathrm{AHE}}$ as a function of the spin-rotation angle $\theta$ (Fig.~\ref{fig0-dft}). Rotating the Mn spins away from the symmetry-forbidden $\Gamma^{5g}$ state ($\theta = 0^\circ$) immediately generates a finite transverse conductivity that grows steadily toward a maximum in the $\Gamma^{4g}$ configuration ($\theta = 90^\circ$) before diminishing symmetrically toward the time-reversed $\Gamma^{5g}$ state ($\theta = 180^\circ$). Throughout this trajectory, symmetry-related configurations at $\theta$ and $180^\circ - \theta$ exhibit nearly identical conductivities, while the close numerical agreement among $\sigma_{xy}$, $\sigma_{yz}$, and $\sigma_{zx}$ confirms that the $[111]$ rotational symmetry is robustly maintained across the calculated spin path. These findings establish that collective spin rotation within a compensated noncollinear manifold offers an efficient, zero-net-moment mechanism to modulate Berry-curvature-driven Hall signals without requiring large external magnetic fields or strong ferromagnetism.}

\noindent \DP{Beyond spin orientation, the intrinsic $\sigma_{xy}^{\mathrm{AHE}}$ exhibits a pronounced sensitivity to the underlying lattice geometry. Systematic calculations for the $\Gamma^{4g}$ configuration ($\theta = 90^\circ$) reveal a strongly nonmonotonic dependence of the intrinsic $\sigma_{xy}^{\mathrm{AHE}}$ on the cubic lattice parameter of Mn$_3$SnN (see Sec.~VII and Fig.~S8 of the Supplemental Material~\cite{SM}). At a broadening parameter of $\eta = 10$~meV, the Fermi-level intrinsic $\sigma_{xy}^{\mathrm{AHE}}$ initially increases from approximately 304~S/cm at the DFT-relaxed lattice parameter of 3.873~\AA\ to 335~S/cm at 3.900~\AA, followed by a pronounced suppression between 3.950 and 4.000~\AA, where $\sigma_{xy}^{\mathrm{AHE}}$ decreases from approximately 299 to 51~S/cm for a lattice expansion of only 1.3\%. At a cubic lattice parameter of 4.031~\AA, corresponding to the experimentally measured out-of-plane lattice parameter of the present film, the calculated $\sigma_{xy}^{\mathrm{AHE}}$ is approximately 63~S/cm, representing a reduction of nearly 79\% relative to that of the DFT-relaxed structure. The accompanying changes in the energy-dependent $\sigma_{xy}^{\mathrm{AHE}}$ and its broadening dependence indicate that lattice expansion redistributes competing Berry-curvature contributions rather than simply rescaling the Hall response. This behaviour can be understood in terms of lattice-induced modifications of orbital hybridization, interband energy separations, and spin-orbit-coupled electronic states near the Fermi level. These findings establish a strong coupling between lattice geometry, electronic structure, and intrinsic Hall transport in Mn$_3$SnN, suggesting that structural variations may contribute substantially to the discrepancy between the calculated and experimentally measured AHC magnitudes. Nevertheless, the isotropic cubic expansion considered here does not explicitly capture possible tetragonal distortions, epitaxial clamping, or anisotropic strain in the experimental thin film.}

\subsection{Angular magneto-transport}
\begin{figure}[!htbp]
    \centering
    \includegraphics[width=0.85\linewidth]{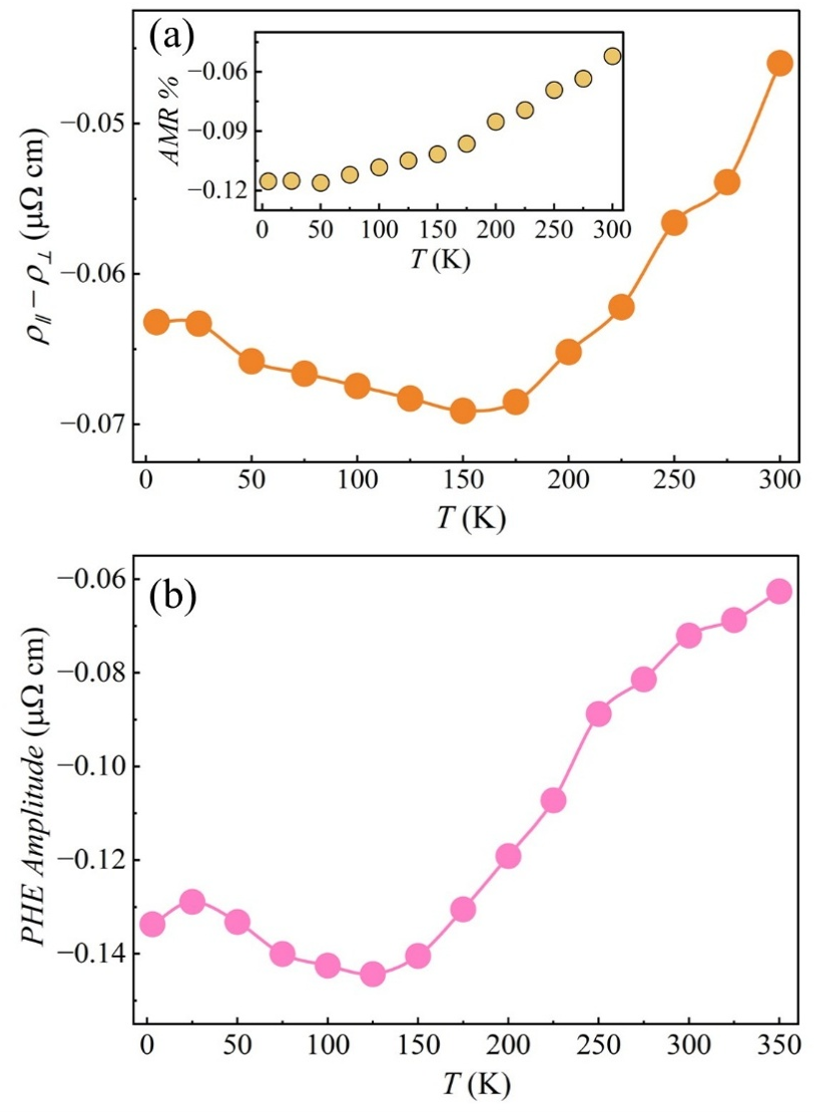}
    \caption{(a) Temperature dependence of the AMR coefficient, $(\rho_{\parallel}-\rho_{\perp})$ extracted from angular dependence of $\rho_{xx}(\phi)$ shown in Fig.~\ref{fig5}(a). The inset shows the AMR \% as a function of temperature. (b) Temperature dependence of the PHE amplitude, extracted from angular dependence of $\rho_{xy}(\phi)$ shown in Fig.~\ref{fig5}(b).}
    \label{fig6}
\end{figure}

\noindent The temperature-dependent evolution of the Hall response discussed above indicates that the transverse transport is strongly sensitive to the magnetic state of $\mathrm{Mn}_3\mathrm{SnN}$. To further probe the associated in-plane transport anisotropy, angle-dependent magneto-transport measurements were performed by varying the angle $\phi$ between the transport current and the in-plane magnetic field to extract anisotropic magnetoresistance (AMR) and planar Hall effect (PHE). Such measurements provide complementary information because the AMR and PHE arise from the angular dependence of the in-plane resistivity tensor and are even under magnetic-field reversal, in contrast to the conventional Hall response. The $\phi$-dependence of $\rho_{xx}$ and $\rho_{xy}$ is expressed as~\cite{li2022anisotropic};

\begin{equation}
    \rho_{xx}(\phi) = \rho_{\perp} + (\rho_{\parallel} - \rho_{\perp}) \cos^2(\phi)
        \label{eq6:expt}
\end{equation}

\begin{equation}
    \rho_{xy}(\phi) = (\rho_{\parallel} - \rho_{\perp}) \cdot \cos(\phi) \cdot \sin(\phi)
    \label{eq7:expt}
\end{equation}

where the difference $(\rho_{\parallel} - \rho_{\perp})$ defines $\rho_{\mathrm{AMR}}$~\cite{li2022anisotropic, nepal2022disorder, kumar2024planar}. In conventional $3d$ ferromagnets, AMR is commonly associated with spin-orbit coupled anisotropic scattering~\cite{li2022anisotropic, kumar2024planar}. In noncollinear antiferromagnets, however, the angular response may also be sensitive to the orientation and symmetry of the magnetic texture and its coupling to the electronic structure. The temperature-dependent AMR and PHE reported in $\mathrm{Mn}_3\mathrm{Sn}$, for example, demonstrate the sensitivity of these responses to changes in its magnetic state~\cite{sharma2023planar}. We measured the angular dependence of both $\rho_{xx}$ and $\rho_{xy}$ at various temperatures and Fig.~\ref{fig5}(a) and (b) show the representative curves measured at 25, 150, 300, and 350 K, respectively. Here we emphasize that these data have been obtained after symmetrizing the measurements performed at the negative and positive field orientations to eliminate any contribution of anomalous Hall voltage that might creep in due to a misalignment between the magnetic field and the plane of the sample. We note that the $\rho_{xx}(\phi)$ exhibits in accordance with Eq.~\ref{eq6:expt} a clear twofold oscillation up to 300 K, as depicted by the solid lines in Fig.~\ref{fig5}(a). However, above 300 K, the angular modulation becomes considerably less distinct and disappears altogether at 350 K. On the other hand, the measured $\rho_{xy}(\phi)$ exhibits a clear two-fold oscillations at all temperatures from 5 to 350 K. However, the conventional $\sin(2\phi)$ dependence of the PHE described by Eq.~(\ref{eq7:expt}) alone does not adequately reproduce the measured $\rho_{xy}(\phi)$. To account for the deviations from this angular dependence, the conventional PHE expression is supplemented with two additional terms representing the mixture of longitudinal AMR and a residual onefold angular contribution. Accordingly, the $\rho_{xy}(\phi)$ is analysed using the following equation;

\begin{equation}
    \rho_{xy}(\phi) = A_{\mathrm{PHE}} \sin(2\phi) + A_{\mathrm{AMR}}^{\mathrm{mix}} \cos(2\phi) + A_{\mathrm{1}} \sin(\phi - \phi_0)
    \label{eq8:expt}
\end{equation}

where $A_{\mathrm{PHE}}$, $A_{\mathrm{AMR}}^{\mathrm{mix}}$ and $A_1$ correspond to the contribution from the PHE, the longitudinal AMR contribution mixed into $\rho_{xy}(\phi)$, and the residual one-fold angular component, respectively. A slight misalignment of the transverse voltage contacts along the direction of current flow can introduce a fraction of the longitudinal voltage into the measured transverse voltage. In accordance with Eq.~(\ref{eq6:expt}), the angular-dependent part of this contribution varies as $\cos(2\phi)$ and is accounted for by the second term in Eq.~(\ref{eq8:expt})~\cite{budhani2021planar}. Departures from the conventional twofold angular dependence of transverse resistivity, including the emergence of a onefold component, have been reported in epitaxial $\mathrm{Mn}_4\mathrm{N}$ films and other thin-film systems~\cite{zhang2022microstructure, yang2025coexistence, ghosh2026antisymmetric}. Such a component is characteristic of additional Hall-like responses whose angular dependence differs from that of the conventional PHE. In magnetically ordered systems, the cancellation of anomalous Hall contributions upon field symmetrization also depends on the magnetic configurations attained under opposite field orientations~\cite{moya2026measuring, li2019chiral}. We therefore supplement the conventional planar Hall expression with the phenomenological term $A_1\sin(\phi - \phi_0)$ to account for the additional angular contribution to $\rho_{xy}(\phi)$. The decomposition of $\rho_{xy}(\phi)$ into its individual components at various temperatures is shown in Fig.~\ref{fig5}(b). The measured $\rho_{xy}(\phi)$ is dominated by the PHE contribution, which exhibits the characteristic two-fold angular dependence. An estimate of the sample tilt was obtained from the antisymmetric component of $\rho_{xy}(\phi)$ at 300 K, following the procedure described in Ref.~\cite{budhani2021planar}. Assuming a predominantly ordinary Hall response, its amplitude of $\sim$ 0.011 $\mu\Omega$ cm and the Hall coefficient at this temperature yield a tilt of 2.1$^\circ$ between the sample plane and the field-rotation plane, corresponding to a maximum perpendicular field of $\sim$0.26 T at an applied field of 7 T. The amplitudes of the AMR and PHE are subsequently extracted from the corresponding angular fits to $\rho_{xx}(\phi)$ and $\rho_{xy}(\phi)$, respectively, and their temperature dependences are summarized in Fig.~\ref{fig6}.

\noindent Figure~\ref{fig6}(a) shows the temperature dependence of the AMR coefficient, $(\rho_{\parallel} - \rho_{\perp})$ extracted from angular dependence of $\rho_{xx}(\phi)$. The AMR coefficient remains negative throughout the measured temperature range, implying that $\rho_{\parallel} < \rho_{\perp}$. Its magnitude increases gradually on warming and reaches a maximum around $\sim$150 K, followed by a progressive reduction at higher temperatures. The AMR ratio, defined as $\left[\frac{(\rho_{\parallel} - \rho_{\perp})}{\rho_{\perp}}\right]\times100$ is shown in the inset of fig.~\ref{fig6}(a). As seen in the figure, it is nearly temperature independent below 50 K and its magnitude decreases with increase in temperature. The PHE peak amplitude also remains negative over the entire investigated temperature range and exhibits a broadly similar temperature dependence, as seen in Fig.~\ref{fig6}(b). Its magnitude increases on warming, reaching a maximum around $\sim$125 K, before decreasing progressively towards higher temperatures. Negative AMR and PHE have also been observed in the inverse triangular spin phase of $\mathrm{Mn}_3\mathrm{Sn}$, where at 300 K and 7 T, the AMR ratio and the magnitude of the PHE amplitude are $\sim$-0.08\% and $\sim$0.2 $\mu\Omega$ cm, respectively, compared to -0.052\% and 0.072 $\mu\Omega$ cm in the present case~\cite{sharma2023planar}. A considerably larger planar Hall resistivity ($\sim$1 $\mu\Omega$ cm at 300 K and 9 T) has been reported in single crystals of $\mathrm{Mn}_3\mathrm{Ge}$~\cite{rai2022unconventional}. In conventional ferromagnets, the sign and magnitude of AMR depend on the relative strengths of spin-dependent $s$--$d$ scattering processes in the presence of spin-orbit coupling~\cite{li2022anisotropic}. However, in noncollinear antiferromagnets, recent theoretical calculations have shown that distortion of the triangular spin configuration can give rise to anisotropic electrical conductivity even in the absence of spin-orbit coupling~\cite{ritzinger2026nonrelativistic}. It is also noteworthy that the enhancement of AMR and PHE coefficients in the intermediate-temperature region occurs within the broad temperature range where an enhancement in $\sigma_{xy}^{\mathrm{AHE}}$ and a broad anomaly in the magnetization is noted. Although the characteristic temperatures of these responses do not coincide exactly, their enhancement within the same broad temperature regime suggests that the evolution of the magnetic configuration influences both the anomalous Hall response and the in-plane transport anisotropy. This interpretation is supported by the first-principles calculations, which reveal nearly degenerate noncollinear magnetic configurations with markedly different intrinsic $\sigma_{xy}^{\mathrm{AHE}}$. The combined experimental and theoretical results thus suggest that the temperature-dependent evolution of the noncollinear magnetic configuration plays an important role in determining the observed magneto-transport behaviour of $\mathrm{Mn}_3\mathrm{SnN}$.

\section{Conclusions}

\noindent In conclusion, we have investigated the AHE and anisotropic magneto-transport in noncollinear kagome antiferromagnetic $\mathrm{Mn}_3\mathrm{SnN}$ thin films. Our results reveal a pronounced nonmonotonic temperature evolution of the $\rho_{xy}^{\mathrm{AHE}}$, which cannot be described by conventional AHE scaling over the entire temperature range using a single set of scaling coefficients. A phenomenological sinusoidal model incorporating a temperature-dependent effective angular parameter captures the observed evolution. Within this framework, the enhancement of the $\sigma_{xy}^{\mathrm{AHE}}$ in the intermediate-temperature regime is consistent with the evolution of the noncollinear spin configuration towards the $\Gamma^{4g}$ orientation, while its suppression on either side of this temperature regime suggests a rotation towards the $\Gamma^{5g}$ orientation. Unlike the ideal $\Gamma^{5g}$ configuration, for which the intrinsic $\sigma_{xy}^{\mathrm{AHE}}$ vanishes due to symmetry-imposed cancellation of the Berry curvature, the magnetic symmetry of the $\Gamma^{4g}$ configuration permits a finite intrinsic $\sigma_{xy}^{\mathrm{AHE}}$. Our results thus highlight the important role of the $\Gamma^{4g}$ component in governing the anomalous Hall response through spin-configuration-induced modifications of the Berry curvature of the electronic bands. First principles calculations indeed establish a strong dependence of the intrinsic $\sigma_{xy}^{\mathrm{AHE}}$ on the noncollinear magnetic configuration. Within the (111) kagome-like planes, the nearly coplanar $120^\circ$ triangular spin order generates a large Berry-curvature contribution and a pronounced anomalous Hall response in the $\Gamma^{4g}$ state, whereas mirror symmetries enforce a cancellation of the relevant net Berry curvature contributions in the ideal $\Gamma^{5g}$ configuration. Tracking intermediate spin configurations through continuous spin rotation about the [111] axis between these limiting states reveals the strong sensitivity of the intrinsic $\sigma_{xy}^{\mathrm{AHE}}$ to the noncollinear spin texture. These calculated results provide microscopic insight into how subtle magnetic symmetry breaking and spin canting govern topological transport and offer a route to tune the Hall response in noncollinear antiferromagnets. Furthermore, angular magneto-transport measurements reveal temperature-dependent AMR and PHE responses, demonstrating that the in-plane transport anisotropy evolves alongside the anomalous Hall response. Collectively, these findings highlight the role of temperature-dependent magnetic symmetry in governing anomalous Hall transport in $\mathrm{Mn}_3\mathrm{SnN}$ thin films.

\section*{Acknowledgments}

\noindent This work was supported as part of the Center for Energy Efficient Magnonics, an Energy Frontier Research Center funded by the U.S. Department of Energy, Office of Science, Basic Energy Sciences, under Award number DE-AC02-76SF00515. Partial support has also come from the National Science Foundation – Grant No. 2309672. H.P and D.P acknowledge the use of the computational facilities on the Frontera supercomputer at the Texas Advanced Computing Center (TACC) via the pathway allocation, DMR23051.

\section{Data Availability}
\noindent The data are available upon reasonable request from the corresponding author.

\bibliography{references}
\end{document}